\documentclass[twocolumn]{aastex701}

\usepackage{color}
\usepackage[dvipsnames]{xcolor}
\usepackage{orcidlink}
\usepackage{CJKutf8}

\newcommand{\as}{\ensuremath{^{\prime\prime}}} %arcseconds
\newcommand{\tbol}{\mbox{$T_{\rm bol}$}} % bolometric 
\newcommand{\msun}{$M_{\odot}$}
\newcommand{\cojtwo}{$^{12}$CO~(2--1)}

\newcommand{\degree}{\mbox{$^{\circ}$}}

\begin{document}

\title{Looking Curvy: Tracing Curved Protostellar Outflows}

\author{Maile Ruiz}
\affiliation{Department of Physics and Astronomy, Williams College, Williamstown, MA 01267, USA}
\email[show]{maileruiz1912@gmail.com}

\author{Michael M.~Dunham}
\affiliation{Department of Physics, Middlebury College, Middlebury, VT 05753, USA}
\email[show]{mdunham@middlebury.edu}

\author{Ian W.~Stephens}
\affiliation{Department of Earth, Environment, and Physics, Worcester State University, Worcester, MA 01602, USA}
\affiliation{Center for Astrophysics | Harvard \& Smithsonian, 60 Garden Street, Cambridge, MA 02138, USA}
\email{istephens\@worcester.edu}

\author{H\'ector G.~Arce}
\affiliation{Department of Astronomy, Yale University, P.O. Box 208101, New Haven, CT 06520, USA}
\email{hector.arce\@yale.edu}

\author{Cheng-Han Hsieh \begin{CJK}{UTF8}{bsmi}(謝承翰)\end{CJK}\orcidlink{0000-0003-2803-6358}}
\affiliation{The NASA Hubble Fellowship Program Sagan Fellow}
\affiliation{Department of Astronomy, The University of Texas at Austin, 2515 Speedway, Stop C1400, Austin, Texas 78712, USA}
\email{chenghan.hsieh\@utexas.edu}

\author{Jaime~E.~Pineda}
\affiliation{Max-Planck-Institut f\"ur extraterrestrische Physik, Giessenbachstrasse 1, D-85748 Garching, Germany}
\email{jaime.e.pineda\@gmail.com}

\author{Tyler L.~Bourke}
\affiliation{SKA Observatory, Jodrell Bank, Lower Withington, Macclesfield SK11 9FT, UK}
\affiliation{Jodrell Bank Centre for Astrophysics, School of Physics and Astronomy, University o fManchester, Oxford Road, Manchester, M13 9PL, UK}
\email{Tyler.Bourke\@skao.int}

\author{Philip C.~Myers}
\affiliation{Center for Astrophysics | Harvard \& Smithsonian, 60 Garden Street, Cambridge, MA 02138, USA}
\email{pmyers\@cfa.harvard.edu}

\begin{abstract}

The origin of the observed offset between the dense core mass function (DCMF) and the stellar initial mass function (IMF), with the IMF systematically about one third of the DCMF across mass scales, remains a key problem in star formation. One possible explanation is that protostellar outflows remove roughly two-thirds of the material that would otherwise accrete onto the forming star. To test this hypothesis, we must investigate the volumes occupied by protostellar outflows. Previous studies have quantified outflow volumes using conical opening angles; however, this approach assumes conical geometries and may misrepresent the curved morphologies commonly observed. We develop a new method to trace and fit power-laws to the curved edges of outflows, and we make this method publicly available as a Jupyter notebook. We apply this technique to 25 protostellar outflows in the Perseus Molecular Cloud with \cojtwo\ observations from the MASSES project. We trace their edges, fit power laws to the profiles, and calculate the fraction of the dense core volume occupied by the outflows. This automated method produces curve fits that visually agree with curves that would be drawn by hand. We find evidence to support previous conclusions that outflows widen during the early evolutionary stages but cease widening in later evolutionary stages, reaching final volume fractions too low to remove half or more of the intitial dense core mass. We show that our results yield broadly similar volume fractions occupied by outflows to those obtained assuming conical morphologies.
\end{abstract}

\section{Introduction}\label{sec:intro}

The distribution of the initial masses of stars, known as the stellar initial mass function (IMF), appears to be invariant across space and time \citep[e.g.,][]{Offner2014_PPVI}. The IMF follows a skewed distribution in log-log space, suggesting a relatively high number of stars with masses $M <~\sim1$~\msun, peaking around 0.1--0.3~\msun\ \citep[e.g.,][]{Kroupa2001,Muench2002,Chabrier2003,Offner2014_PPVI}.
The existence of this seemingly invariant IMF motivates many scientific questions about star formation, including the question: {\it What sets the initial mass of a star?}
  
One clue to the origin of stellar masses comes from studying the masses of dense molecular cores.  These structures, which have typical radii of $0.05-0.1$~pc \citep[e.g.,][]{DiFrancesco2007,WardThompson2007,bergin2007:cores}, are the densest portions of molecular clouds and the parent structures from which stars form.
\citet{Alves2007} measured dense core masses in the Pipe Nebula 
and used this distribution to derive the Dense Core Mass Function (DCMF), showing that it appears to have the same functional form as the IMF, but shifted to higher masses by approximately a factor of three. Similar results have been found by numerous other studies \citep[e.g.,][]{motte1998:oph,motte2001:mm,andre2010:gb,konyves2015:herschel,motte2022:cmf}, suggesting a shift between the IMF and DCMF by factors of 2--5.
Although we cannot yet speak to the universality of the DCMF, if it is indeed the same functional form of the IMF except shifted to higher masses by factors of 2--5, that would imply that forming stars lose between $50\% - 80\%$ of their initial parent core mass.

The apparent mass shift between the IMF and the DCMF introduces a key open question in low-mass star formation: \textit{How do young stars seemingly lose 50\% or more of their available mass reservoir during formation?} One possible answer is that protostellar outflows may be capable of driving away this significant portion of mass from a forming star system. If so, outflows could be a key component in regulating accretion onto stars and setting their final masses.

Previous studies have proposed that if protostellar outflows widen as they evolve, they may eventually become broad enough to account for the observed mass discrepancy. Indeed, the canonical picture of outflow evolution features outflows that widen over time to form conical cavities with full opening angles approaching 180\textdegree, which would allow them to remove a substantial fraction of the initial core mass \citep{Arce2006}.  However, follow-up studies over the past two decades have produced mixed results, with many indicating that protostellar outflows do not approach such extreme opening angles \citep[e.g.,][]{Seale2008,Velusamy2014,Hsieh2017,Dutta2020,Habel2021, Hsieh2023}.

Recently, \citet{Dunham2024} developed a quantitative method to measure a conical outflow opening angle and employed it on 46 protostellar outflows in the Perseus Molecular Cloud \citep[$d=300$~pc;][]{Zucker2018,Zucker2019}, observed in \cojtwo~by the MASSES ({\underline M}ass {\underline A}ssembly of {\underline S}tellar {\underline S}ystems and their {\underline E}volution with the {\underline S}MA) project (see Section \ref{sec:Sources} for more details on the MASSES project and observations).  They found evidence that protostellar outflows rapidly widen at early stages but cease widening in later stages, reaching maximum opening angles of approximately 90\textdegree\ by the Class 0/I boundary of \tbol~=~70~K \citep{Dunham2024}.  As an important aside, we note here that protostars can be divided into younger Class 0 protostars and older Class I protostars, with the physical boundary intended to be the point when half of the final stellar mass has accreted \citep{andre1993:class0}.  Since this is difficult to measure in practice, the Class of a protostar is typically determined using its bolometric temperature (\tbol), defined as the temperature of a blackbody that has the same flux-weighted mean frequency as the observed spectral energy distribution of the object \citep{myers1993:tbol}.  \tbol\ increases as a protostar ages, with the Class 0/I boundary set at \tbol~=~70~K \citep{Chen1995}.

Although assuming that protostellar outflows have conical morphologies and measuring conical opening angles is simple and convenient, it ignores the more complicated geometries that protostellar outflows frequently display.  In practice, protostellar outflows often appear curved and asymmetrical, and may even display different position angles between the two lobes. These structures are ignored when a single cone is fit to the entire outflow. The assumed conical geometry of protostellar outflows may over- or under-estimate the true volume that a protostellar outflow occupies in is molecular core. 
To accurately estimate the fraction of the volume of a protostellar core occupied by its outflow, we must account for these non-conical geometries.  While \citet{Habel2021} accounted for these geometries by fitting power-laws to protostellar outflow cavities detected in near-infrared scattered light images, to date no such analysis has been performed on (sub)millimeter $^{12}$CO outflow images.

In this work, we revisit the Class 0 and I protostellar outflows in the Perseus Molecular Cloud observed in \cojtwo~with the MASSES project, all of which have conical opening angles previously measured by \citet{Dunham2024}.  We build a Python pipeline that fits power laws to the detected morphologies of the protostellar outflows and calculates the fraction of volume each outflow occupies in its molecular core. The organization of this paper is as follows: in Section \ref{sec:Sources}, we briefly summarize the observations used in this work. In Section \ref{sec:Methods}, we outline the fitting method we use to capture the curved morphologies of the outflows.  We present our results on the curvature of protostellar outflows and fractional volume growth in Section \ref{sec:Results}, and we compare these results to those obtained by \citet{Dunham2024} in Section \ref{sec:Comparison}.  In Section \ref{sec:Discussion} we discuss the implications of our results as well as limitations of our method and necessary future work.  Finally, we summarize our main findings in Section \ref{sec:Conclusion}.

\section{Observations}\label{sec:Sources}

\subsection{Outflow Observations}
The MASSES survey, initiated in 2014, provided a complete census of the 74 protostars and candidate first hydrostatic cores known within the Perseus Molecular Cloud at the time of the survey inception.  A complete description of the observations, data reduction, and imaging strategies, along with public data releases, are given by \citet{Stephens2018,Stephens2019}, and key survey results are presented in \citet{lee2015:masses,lee2016:masses,offner2016:masses,frimann2017:masses,stephens2017:masses,pokhrel2018:masses,agurtogangas2019:masses,andersen2019:masses,heimsoth2022:masses,Myers2023,Dunham2024}.  The observations were taken with the Submillimeter Array \citep[SMA][]{ho2004:sma}.  Perseus was selected for this survey given its high number of young protostellar systems and its relative proximity \citep[$d\sim300$~pc][]{Zucker2018, Zucker2019}. Furthermore, its northern declination ($\delta~\sim+30^\circ$) ensured an ideal geometric configuration for SMA interferometry. Observations were conducted in two array configurations at 230 and 345~GHz, yielding both continuum maps and spectral line cubes. Depending on the chosen visibility weighting, the resulting spatial resolutions spanned 1\as--4\as, which corresponds to physical scales of 300--1200~au.  In this paper we consider only the \cojtwo\ data, as previously analyzed by \citet{Dunham2024}.

In total, \citet{Dunham2024} measured conical outflow opening angles for 46 different outflows in the MASSES sample. Of these 46, we were able to measure the curved morphologies of 25, with more details on why our current method fails on almost half the MASSES sample given in Appendix \ref{ap:untrace}. We summarize the properties of these targets in Table \ref{tab:obs_tab}, 
including the object name, coordinates, bolometric temperature, beam size, systemic velocity, and the velocity ranges used to generate integrated intensity (moment 0) maps for the blueshifted and redshifted outflow lobes.  Additional information on these targets, including alternative identifiers, the large-scale region of Perseus in which each is located, and imaging details can be found in \citet{Dunham2024} and \citet{Stephens2018, Stephens2019}.  Protostellar coordinates are sourced from MASSES 1.3~mm continuum data \citep{Pokhrel2018, Stephens2018} or the VANDAM (VLA/ALMA Nascent Disk and Multiplicity) survey \citep{Tobin2016, Tobin2018}, while 
bolometric temperatures are taken from eHOPS \citep[Extension of the Herschel Orion Protostar Survey;][]{Pokhrel2022}. 

\begin{table*}[t]
\centering
\caption{MASSES Protostars with Measured Outflow Curvature}
\label{tab:obs_tab}

\scriptsize
\setlength{\tabcolsep}{3pt}
\renewcommand{\arraystretch}{1}

\begin{tabular}{lcccccccc}
\hline \hline
Source & R.A. & Dec. & $\tbol$ & Beam (") & BPA ($^{\circ}$) & $v_{\rm sys}$ & $v_{\rm blue}$ & $v_{\rm red}$ \\
\hline

Per-emb~1  & 03 43 56.770 & $+$32 00 49.865 & 24.1  & 1.6 $\times$ 1.2 & $-51$ & 9.4  & 2.0--5.0   & 13.0--16.0 \\
Per-emb~2  & 03 32 17.915 & $+$30 49 48.033 & 30.9  & 2.8 $\times$ 2.6 & $-27$ & 7.0  & 2.0--5.0   & 9.0--12.0 \\
Per-emb~3  & 03 29 00.554 & $+$31 11 59.849 & 33.8  & 3.4 $\times$ 2.0 & $-53$ & 7.3  & -2.0--2.0  & 10.0--14.0 \\
Per-emb~5  & 03 31 20.931 & $+$30 45 30.334 & 35.9  & 2.8 $\times$ 2.6 & $-30$ & 7.3  & -1.0--4.0  & 10.0--15.0 \\
Per-emb~6  & 03 33 14.404 & $+$31 07 10.715 & 75.8  & 1.9 $\times$ 1.8 & $+76$ & 6.2  & 2.0--4.5   & 7.5--10.0 \\
Per-emb~10 & 03 33 16.412 & $+$31 06 52.384 & 34.6  & 1.3 $\times$ 1.0 & $+89$ & 6.4  & 2.0--5.5   & 8.5--12.0 \\
Per-emb~11 & 03 43 57.055 & $+$32 03 04.669 & 34.4  & 2.0 $\times$ 1.9 & $+46$ & 9.0  & 2.5--5.0   & 12.0--14.5 \\
Per-emb~17 & 03 27 39.120 & $+$30 13 02.526 & 54.8  & 2.2 $\times$ 1.8 & $-80$ & 6.0  & 0.0--3.0   & 9.0--12.0 \\
Per-emb~19 & 03 29 23.498 & $+$31 33 29.173 & 59.5  & 2.9 $\times$ 2.7 & $+3$  & 7.8  & 4.5--7.0   & 10.0--12.5 \\
Per-emb~20 & 03 27 43.199 & $+$30 12 28.962 & 62.1  & 2.4 $\times$ 1.9 & $+76$ & 5.3  & 0.0--3.0   & 7.0--10.0 \\
Per-emb~21 & 03 29 10.690 & $+$31 18 20.150 & 56.5  & 1.9 $\times$ 1.5 & $+79$ & 9.0  & -2.0--5.0  & 11.0--18.0 \\
Per-emb~22 & 03 25 22.353 & $+$30 45 13.213 & 43.9  & 3.2 $\times$ 2.7 & $-3$  & 4.3  & -4.0--2.0  & 6.0--12.0 \\
Per-emb~24 & 03 28 45.297 & $+$31 05 41.693 & 67.0  & 2.5 $\times$ 2.0 & $+83$ & 7.8  & 0.5--3.0   & 12.0--14.5 \\
Per-emb~25 & 03 26 37.490 & $+$30 15 27.900 & 63.4  & 2.0 $\times$ 1.3 & $-86$ & 5.8  & 3.0--4.0   & 6.0--7.0 \\
Per-emb~26 & 03 25 38.870 & $+$30 44 05.300 & 41.9  & 1.9 $\times$ 1.8 & $+65$ & 5.4  & -5.0--0.0  & 10.0--15.0 \\
Per-emb~27 & 03 28 55.560 & $+$31 14 37.170 & 50.2  & 2.1 $\times$ 2.1 & $-88$ & 8.1  & 1.5--4.5   & 10.5--13.5 \\
Per-emb~30 & 03 33 27.330 & $+$31 07 10.290 & 96.9  & 3.7 $\times$ 3.1 & $+81$ & 6.9  & 1.0--4.0   & 10.0--13.0 \\
Per-emb~34 & 03 30 15.190 & $+$30 23 49.110 & 97.6  & 3.6 $\times$ 2.9 & $+83$ & 5.7  & 1.0--4.0   & 8.0--11.0 \\
Per-emb~36 & 03 28 57.360 & $+$31 14 15.610 & 95.1  & 3.4 $\times$ 3.0 & $+89$ & 6.9  & -3.0--3.0  & 11.0--17.0 \\
Per-emb~40 & 03 33 16.650 & $+$31 07 54.810 & 128.9 & 3.3 $\times$ 2.8 & $+88$ & 7.4  & 1.5--4.0   & 9.0--11.5 \\
Per-emb~46 & 03 28 00.420 & $+$30 08 01.010 & 228.6 & 3.2 $\times$ 2.8 & $+81$ & 5.2  & 1.5--4.0   & 7.0--9.5 \\
Per-emb~50 & 03 29 07.764 & $+$31 21 57.162 & 101.4 & 1.8 $\times$ 1.5 & $+71$ & 7.6  & 1.5--4.0   & 11.0--13.5 \\
Per-emb~53 & 03 47 41.577 & $+$32 51 43.745 & 275.4 & 2.0 $\times$ 1.7 & $-56$ & 11.0 & 3.0--8.0   & 12.0--17.0 \\
Per-emb~56 & 03 47 05.422 & $+$32 43 08.330 & 310.4 & 2.2 $\times$ 2.1 & $+43$ & 11.0 & 6.0--10.0  & 12.0--16.0 \\
Per-emb~62 & 03 44 12.973 & $+$32 01 35.289 & 320.6 & 2.9 $\times$ 2.5 & $-89$ & 8.6  & 1.0--6.5   & 11.5--17.0 \\

\hline
\end{tabular}

\begin{minipage}{0.95\linewidth}
\scriptsize
$^{\rm a}$ Positions from MASSES or VANDAM.\\
$^{\rm b}$ $\tbol$ from \citet{Pokhrel2022}.\\
$^{\rm c}$ Beam sizes and position angles from \citet{Stephens2019}.\\
$^{\rm d}$ Velocity ranges from \citet{Stephens2018,Stephens2019}.
\end{minipage}

\end{table*}

\subsection{Dense Molecular Core Observations}\label{sec_obs_cores}

As described in more detail in Section \ref{sec:volfrac}, we require knowledge of the diameters of each protostellar core in our sample in order to calculate the volume fraction of these cores occupied by their curved outflows.  We adopt the core diameters measured by \citet{Enoch2009} from their 1.1~mm single-dish dust continuum survey of the Perseus molecular cloud. Physical dimensions for the Per-emb molecular cores are listed in Table~\ref{tab:diameters}. We adopted the Full Width at Half Maximum (FWHM) of the major and minor axes from \citet{Enoch2009} and calculated the geometric mean for each source. These values were deconvolved with a 31\as\ beam following the methodology of \citet{Enoch2009} to estimate the intrinsic angular diameters. For a subset of sources lacking individual FWHM measurements (indicated by footnote $f$ of Table \ref{tab:diameters}), we applied representative mean values derived from the broader sample. These angular scales were converted to physical distances in au assuming a distance of 300~pc, and subsequently translated into pixel scales using the pixel sizes of our \cojtwo\ images (120~au~pixel$^{-1}$), since the power-law functions used to trace the curvature of the outflows are defined in pixel units. These core diameters were then used to determine the fractional volume occupied by the outflow cavities, as described in Section~\ref{sec:volfrac}.  
It is worth noting that larger core diameters are typically observed in NH$_3$ dense gas observations than in dust continuum observations \citep{pineda2010:cores,pineda2026:cores}, thus our adopted diameters may be lower limits to the true core diameters.

\begin{table*}
\centering
\caption{Diameter measurements for Per-emb Molecular Cores}

\begin{tabular}{l|cccccc}
\hline
 & \multicolumn{3}{c}{Observed FWHM} & \multicolumn{3}{c}{Derived Diameter} \\
\cline{2-7}
Name & Maj.$^{\rm a}$ ({\as}) & Min.$^{\rm a}$ ({\as}) & Geom.$^{\rm b}$ ({\as})
     & Deconv.$^{\rm c}$ ({\as}) & (au)$^{\rm d}$ & (pixels)$^{\rm e}$ \\
\hline

Per-emb 1 & 57.0 & 46.0 & 51.2 & 40.8 & 12227 & 101.9 \\ 
Per-emb 2 & 44.0 & 41.0 & 42.5 & 29.0 & 8710 & 72.6 \\ 
Per-emb 3 & 63.0 & 44.0 & 52.6 & 42.6 & 12767 & 106.4 \\ 
Per-emb 5 & 48.0 & 41.0 & 44.4 & 31.7 & 9520 & 79.3 \\ 
Per-emb 6 & 64.0 & 59.0 & 61.4 & 53.1 & 15917 & 132.6 \\ 
Per-emb 10 & 64.0 & 59.0 & 61.4 & 53.1 & 15917 & 132.6 \\ 
Per-emb 11 & 55.0 & 46.0 & 50.3 & 39.6 & 11883 & 99.0 \\ 
Per-emb 17 & 54.0 & 44.0 & 48.7 & 37.6 & 11285 & 94.0 \\ 
Per-emb 19 & 56.0 & 42.0 & 48.5 & 37.3 & 11189 & 93.2 \\ 
Per-emb 20 & 60.0 & 52.0 & 55.9 & 46.5 & 13940 & 116.2 \\ 
Per-emb 21 & 58.0 & 52.0 & 54.9 & 45.3 & 13600 & 113.3 \\ 
Per-emb 22 & 79.0 & 45.0 & 59.6 & 50.9 & 15279 & 127.3 \\ 
Per-emb 24 & 58.0 & 55.0 & 56.5 & 47.2 & 14164 & 118.0 \\ 
Per-emb 25 & 45.0 & 39.0 & 41.9 & 28.2 & 8453 & 70.4 \\ 
Per-emb 26 & 55.0 & 53.0 & 54.0 & 44.2 & 13261 & 110.5 \\ 
Per-emb 27 & 63.0 & 47.0 & 54.4 & 44.7 & 13416 & 111.8 \\ 
Per-emb 30 & 68.0 & 61.0 & 64.4 & 56.5 & 16936 & 141.1 \\ 
Per-emb 34 & 76.0 & 44.0 & 57.8 & 48.8 & 14645 & 122.0 \\ 
Per-emb 36 & 63.0 & 47.0 & 54.4 & 44.7 & 13416 & 111.8 \\ 
Per-emb 40$^{\rm f}$ & 62.2 & 50.1 & 55.7 & 45.8 & 13752 & 114.6 \\ 
Per-emb 46$^{\rm f}$ & 62.2 & 50.1 & 55.7 & 45.8 & 13752 & 114.6 \\ 
Per-emb 50 & 85.0 & 72.0 & 78.2 & 71.8 & 21548 & 179.6 \\ 
Per-emb 53 & 91.0 & 63.0 & 75.7 & 69.1 & 20724 & 172.7 \\ 
Per-emb 56$^{\rm f}$ & 62.2 & 50.1 & 55.7 & 45.8 & 13752 & 114.6 \\ 
Per-emb 62$^{\rm f}$  & 62.2 & 50.1 & 55.7 & 45.8 & 13752 & 114.6 \\ 
\hline
\end{tabular}

\vspace{0.5em}

\begin{minipage}{0.95\linewidth}
\scriptsize
$^{\rm a}$ The FWHM of the major and minor axis as measured by \citet{Enoch2009}.\\
$^{\rm b}$ The FWHM geometric mean as calculated from the FWHM of the major and minor axis.\\
$^{\rm c}$ Following \citet{Enoch2009}, the FWHM geometric mean was deconvolved with a 31{\as} beam to derive the estimated source diameters.\\
$^{\rm d}$ Calculated from the decovolved geometric mean diameters in au with a distance of 300~pc (\citep{Dunham2024}).\\
$^{\rm e}$ Translated by resolution of 120~au~pixel$^{-1}$.\\
$^{\rm f}$ For sources lacking specific FWHM measurements in \citet{Enoch2009}, we substituted the mean values derived from the rest of the source population.\\

\end{minipage}

\label{tab:diameters}
\end{table*}

\section{Method}\label{sec:Methods}

To capture the curvature of protostellar outflows, we developed a novel Python pipeline that fits power-laws to the shapes of the redshifted or blueshifted lobes individually. Specifically, after tracing out the outflow edges and rotating the image so that the outflow axis is aligned with the y-axis (as described in more detail below), we fit the following function to the traced edges:

\begin{equation}\label{eq:powerlaw}
    y=ax^p \qquad ,
\end{equation}
where $a$ and $p$ are treated as free parameters.  We assume a power-law due to its simplicity and broad applicability. This approach reduces to conical outflow morphologies when the power-law index is held fixed at $p=1$, but naturally generalizes to non-conical geometries when $p$ is treated as a free parameter.  In this sense, the method reproduces traditional results where those assumptions are valid, while extending to more complex morphologies.  Our method is optimized for outflow lobes that have continuously detected edges and are symmetrical between the two sides of the outflow axis (but not necessarily symmetrical between the two lobes), with a summary of outflow morphologies not currently well-fit by our method given in Appendix \ref{ap:untrace}.  Future improvements are planned to increase the applicability of our method, as described in Section \ref{sec_discussion_future}.  We make our code publicly available via a Jupyter notebook through a GitHub repository\footnote{The GitHub repository is available at https://github.com/maileruiz1912/Curve-Tracer, with the version of the code used in this publication permanently accessible via Zenodo \citep{ruiz2026:zenodo}.  Any queries about this code, including the availability of updated versions incorporating future work described in Section \ref{sec_discussion_future}, should be directed to the first two authors of this paper.}.

\subsection{Identifying Outflow Edges}\label{sec_method_identify}

We start with the blueshifted and redshifted integrated intensity maps for each outflow from \citet{Dunham2024}, with the velocity limits of integration used by Dunham et al.~to produce these maps listed in Table \ref{tab:obs_tab}.  These limits were determined by Dunham et al.~by selecting all velocities where outflow emission is clearly detected while simultaneously avoiding the lowest velocity channels dominated by cloud contamination. To begin, we apply a circular mask centered on the protostar with a radius of $4^{\prime\prime}$ to avoid over-interpreting beam-smeared structure. Regions of detected emission that are clearly not part of the outflow (and are instead due to cloud contamination, nearby outflows. and/or incompletely cleaned sidelobe emission) are removed with manually placed masks.  We additionally mask the full outflows beyond the vertical distance at which each outflow begins to curve back in on itself, as such a morphology can no longer be traced by a power-law and is often due to decreased sensitivity near the edges of the primary beam.

Each integrated intensity map is rotated by the position angle of the outflow so that it is oriented approximately vertically.  We start with the position angles reported by \citet{Dunham2024}, but to account for uncertainties in their reported values, we generate nine different rotated images for each lobe of each outflow in steps of 1\degree, centered on the position angle reported by Dunham et al.  If it is found in subsequent steps that the best-fit position angle is at the edge of this initial 9\degree\ range, we expand the range as necessary (see Section \ref{sec_method_fitting} for details).

\begin{figure}[t]
\centering
\includegraphics[width=\columnwidth]{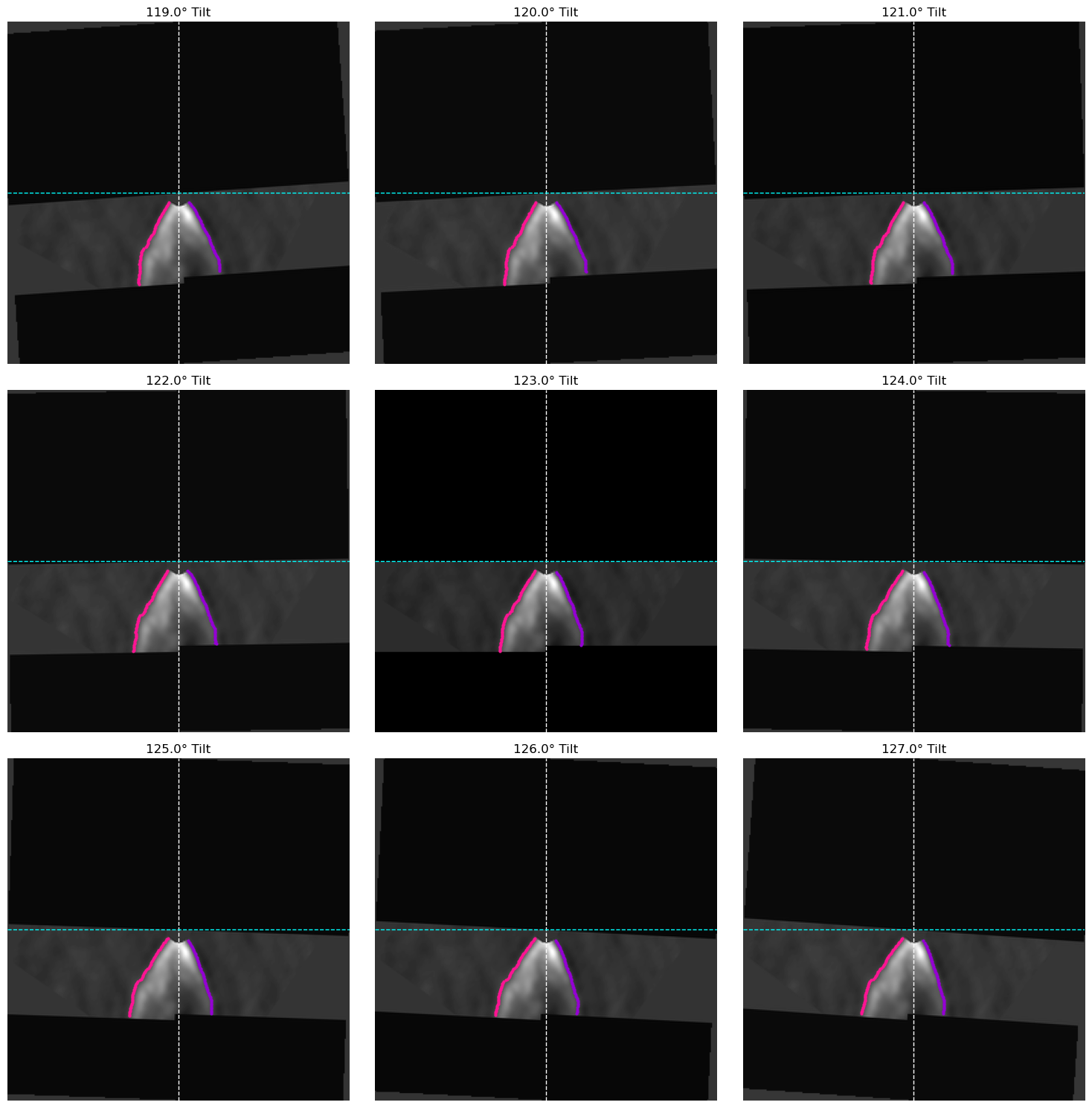}
\caption{An example of the traced edges of the redshifted lobe of the Per-emb~5 outflow for the nine different position angles considered (see text for details).  The pink lines trace the left edge of the outflow and the purple lines trace the right edge of the outflow.}
\label{fig:tilts}
\end{figure}

For each rotated integrated intensity map, we identify the left edge of the outflow by identifying the first pixel (from left-to-right) in each row with an intensity value above a specified threshold.  We use a 3$\sigma$ threshold by default, but occasionally use higher thresholds (up to 5$\sigma$) for maps with significant sidelobe contamination. We then identify the right edge of the outflow by repeating the above procedure, except measuring right-to-left in each row of pixels.  A visual example of our outflow edge identification method in action is displayed in Figure~\ref{fig:tilts} for the redshifted lobe of the outflow driven by Per-emb 5. We note here that our edge-detection method is simpler than that adopted by \citet{Habel2021}, who identified cavity edges as near-infrared intensity inflection points in each horizontal row of pixels across the cavity, due to the fact that our cavity edges are much less well-resolved than those in the high-resolution, near-infrared {\it Hubble Space Telescope} images analyzed by Habel et al.

At this step in the pipeline, we manually evaluate whether the redshifted, blueshifted, or both parts of the outflow are suitable to proceed to fit with a power-law. Factors that influence this decision are signal-to-noise and clarity of the outflow structure.  More complete descriptions of the scenarios where our method fails to provide adequate fits are given in Appendix \ref{ap:untrace}.

\subsection{Fitting Power-laws}\label{sec_method_fitting}

For each rotated image of each outflow lobe, we fit the power-law defined in Equation \ref{eq:powerlaw} to the outflow edges identified as described above in Section \ref{sec_method_identify} (note that $p=1$ corresponds to a cone, and $p=2$ corresponds to a paraboloid.)  In practice, we fit linear functions to the points in log-log space, setting the y-intercept of the fit as $\log a$ and the slope of the fit as $p$.  We fit a single power-law simultaneously to both the left and right edges by collapsing the two edges into the same quadrant, effectively assuming symmetry between the two edges.

Fitting in log-log space allows us to more robustly identify and remove outliers in the traced curved pixel positions. We address these outliers in two ways. We first remove points whose x-coordinate lies more than three standard deviations from the mean x-coordinate. This removes points that either originate from structures unrelated to the outflow or result from artifacts introduced during the masking process. We then fit the remaining data using the RANSAC algorithm, which separates the datapoints into inliers and outliers and only performs the fit using the inliners. The residual threshold is left unspecified (\texttt{residual\_threshold=None}), allowing the \texttt{scikit-learn} implementation to automatically determine the inlier threshold using the Median Absolute Deviation (MAD) of the target values. Data points with residuals exceeding this automatically determined threshold are classified as outliers and excluded from the final fit. Unlike the standard deviation, which can be strongly influenced by extreme values, the MAD provides a robust measure of the typical spread of the data, making it well suited for fitting noisy outflow edges. We found that the combination of removing extreme x-values and applying RANSAC with a MAD-based residual threshold produced reliable fits to the outflow boundaries.

Since we perform these fits for each image rotation, we determine the best-fit position angle for each lobe of each outflow by selecting the rotation that produces the fit with the lowest reduced chi-squared value. If this best-fit position angle is located at the edge of our initial grid of 9 position angles considered, we expand the grid in that direction until the reduced chi-squared values begin to increase to be certain that we have truly found the best-fit position angle. To avoid non-physical results, we exclude position angles if more than a certain percentage of the datapoints are removed by the outlier rejection described above.  By default, we set this percentage to 20\%, but sometimes use higher values for traced edges that suffer from higher noise.

\begin{figure}[t]
\centering
\includegraphics[width=\columnwidth]{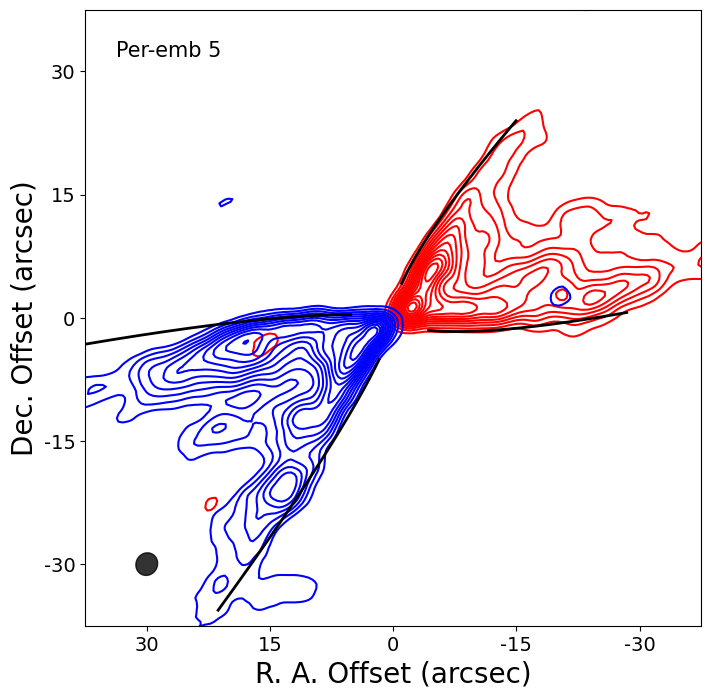}
\caption{An example of the traced edges of an outflow (Per-emb 5, in this case).  The blue and red contours show blueshifted and redshifted integrated intensity (moment 0) maps, with the best-fit power-law overplotted with solid black lines. The synthesized beam is shown in the lower left corner.}
\label{fig:bothfit}
\end{figure}

As a demonstration of the results of our method, Figure \ref{fig:bothfit} shows our best-fit power-law for the Per-emb~5 outflow lobes.

\subsection{Computing Fractional Volume Occupied by Outflow}
\label{sec:volfrac}

We use the power laws calculated for each outflow lobe to calculate the fractional volume of the dense protostellar core occupied by that lobe.  
We assume that each molecular core is perfectly spherical with a radius $R$ that is half the core diameter tabulated in Table \ref{tab:diameters}, and we assume that the outflow geometries determined from our fitting procedure extend all the way out to the core outer radii given in Table \ref{tab:diameters}. We then calculate the volume occupied by the ouflow lobe by integrating our best-fit function in cylindrical coordinates $(s,\phi,z)$, where the volume element is $s\,\mathrm{d}s\,\mathrm{d}\phi\,\mathrm{d}z$:  
\begin{equation}
\label{eq:volume_derivative}
V_{\rm lobe} = \int_{0}^{2\pi} \int_{0}^{s_{\max}}
\int_{as^{p}}^{+\sqrt{R^{2} - s^{2}}}
s \,\mathrm{d}z\,\mathrm{d}s\,\mathrm{d}\phi,
\end{equation}

\begin{figure}[t]
\centering
\includegraphics[width=0.8\columnwidth,
trim={4cm 4cm 4cm 4cm}, clip]{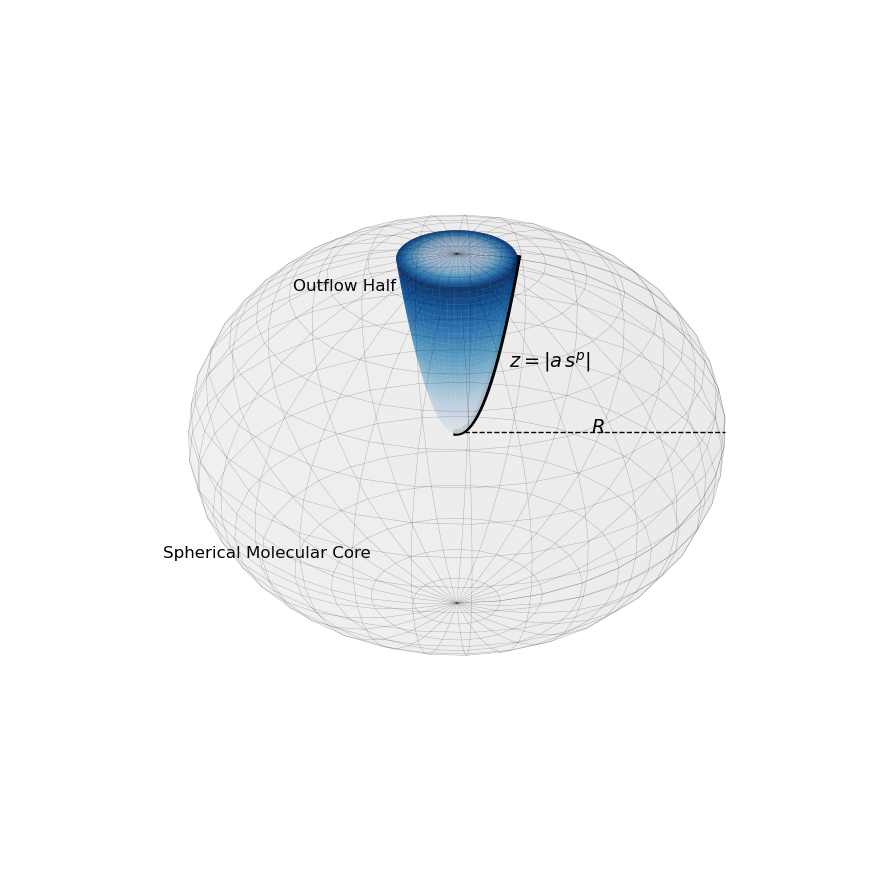}
\caption{A visual representation of the components that calculate the fraction of volume an outflow lobe occupies in its molecular core: the power law $z = |a\,s^{p}|$ and spherical radius $R$, as well as 3-D representations of the outflow lobe and its spherical molecular core.}
\label{fig:3d}
\end{figure}

The lower bound in $z$ is defined by the wall of the outflow ($z_{\rm min} = a\,s^{p}$, where $a$ and $p$ are the best-fit parameters for that lobe), and the upper bound is given by the assumed spherical surface of the molecular core ($z_{\rm max} = +\sqrt{R^{2} - s^{2}}$). The radial limit $s_{\max}$ is determined by numerically solving for the radial coordinate where the outflow lobe and sphere intersect.  Figure~\ref{fig:3d} visualizes these components.

Finally, the enclosed volume is normalized by the total volume of the sphere,
\begin{equation}
\label{eq:core_volume}
V_{\mathrm{sphere}} = \frac{4}{3}\pi R^{3}.
\end{equation}
The resulting dimensionless quantity $V_{\rm lobe} / V_{\mathrm{sphere}}$ represents the volume fraction occupied by that outflow lobe.

\section{Results}\label{sec:Results}

\begin{figure*}
\centering
\includegraphics[width=\textwidth]{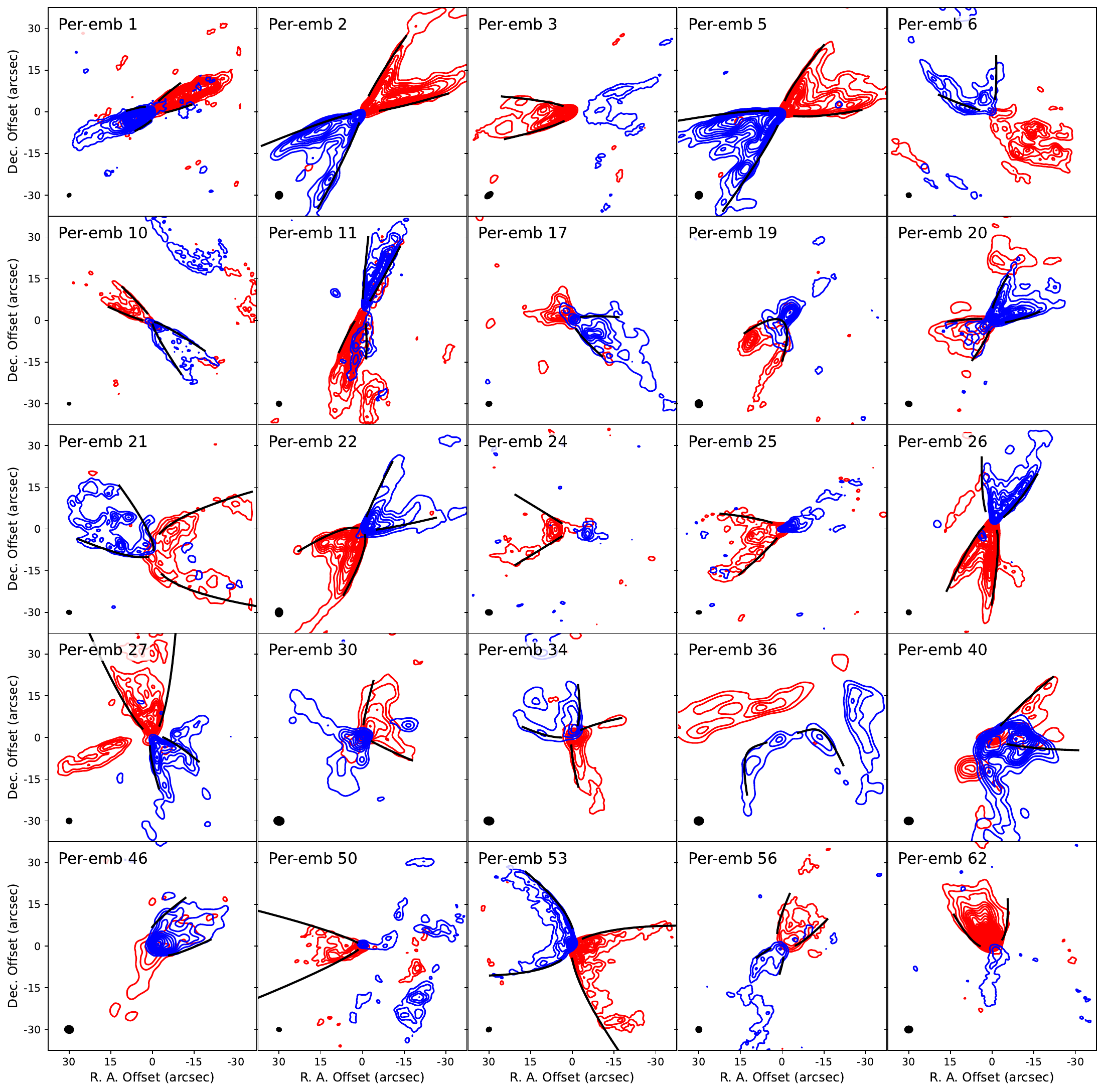}
\caption{The 25 protostellar outflows with at least one lobe well-fit by a power-law.  The power-law fits are plotted with solid black lines on top of the redshifted and blueshifted integrated intensity (moment 0) \cojtwo\ maps for Per-emb~1, 2, 3, 5, 6, 7, 10, 11, 13, 17, 19, 20, 21, 22, 24, 25, 26, 27, 30, 34, 36, 40, 46, 50, 53, 56, and 62. Contours start at 3~$\sigma$, where $\sigma$ represents the 1$\sigma$ rms in the blueshifted (for blue contours) or redshifted (for red contours) integrated intensity images, and increase in steps of 4$\sigma$.  The synthesized beams are shown in the lower left of each panel.}
\label{fig:theBigOne}
\end{figure*}

In total, we successfully fit power-laws to at least one lobe of 25 of the 46 outflows presented in \citet{Dunham2024}, with Appendix \ref{ap:untrace} describing the scenarios where our method fails to provide adequate fits.  The best-fit parameters (and their statistical fit uncertainties) are listed in Table \ref{curve_res}, and the best-fit power-laws for each outflow lobe are displayed in Figure \ref{fig:theBigOne}. Visually, the curvature traced by the power-law fits often captures the shapes of the outflows much better than the 
conical fits presented in \citet{Dunham2024}, especially for substantially curved outflows (e.g., Per-emb~5, Per-emb~26, Per-emb~53), and for outflows with asymmetrical lobes (e.g., Per-emb~21, Per-emb~22, Per-emb~27, Per-emb~53).  These results suggest that our method better recovers the true volumes occupied by these outflows.

\begin{table*}
\centering
\caption{Best-Fit Power-Law Outflow Morphologies}
\label{curve_res}

\small

\setlength{\tabcolsep}{10pt} 

\begin{tabular}{lcccccc}
\hline
Source & $T_{\rm bol}$~(K) & Shift$^{\rm a}$ & $PA$~(\textdegree)$^{\rm b}$ & $a^{\rm c}$ & $p^{\rm d}$ & $f_{\rm vol}^{\rm e}$  \\
\hline

Per-emb 1 & 24.1 & Red & 118.0 & $0.24 \pm 0.11$ & $2.08 \pm 0.21$ & $0.025 \pm 0.015$ \\
~ & ~ & Blue & 113.0 & $(1.5 \pm 1.1)\times10^{-3}$ & $4.17 \pm 0.36$ & $0.028 \pm 0.015$ \\
Per-emb 2 & 30.9 & Red & 126.0 & $0.89 \pm 0.04$ & $1.27 \pm 0.02$ & $0.066 \pm 0.005$ \\
~ & ~ & Blue & 132.0 & $1.15 \pm 0.09$ & $1.19 \pm 0.03$ & $0.060 \pm 0.009$ \\
Per-emb 3 & 33.8 & Red & 94.0 & $0.18 \pm 0.02$ & $1.98 \pm 0.05$ & $0.039 \pm 0.007$ \\
Per-emb 5 & 35.9 & Red & 120.0 & $0.34 \pm 0.06$ & $1.45 \pm 0.01$ & $0.101 \pm 0.006$ \\
~ & ~ & Blue & 122.0 & $0.73 \pm 0.09$ & $1.26 \pm 0.04$ & $0.086 \pm 0.017$ \\
Per-emb 6 & 75.8 & Blue & 34.0 & $0.57 \pm 0.16$ & $1.24 \pm 0.09$ & $0.109 \pm 0.055$ \\
Per-emb 10 & 34.6 & Red & 56.0 & $1.02 \pm 0.14$ & $1.54 \pm 0.06$ & $0.016 \pm 0.004$ \\
~ & ~ & Blue & 45.0 & $0.93 \pm 0.17$ & $1.45 \pm 0.07$ & $0.022 \pm 0.007$ \\
Per-emb 11 & 34.4 & Red & 167.0 & $0.60 \pm 0.26$ & $1.65 \pm 0.19$ & $0.028 \pm 0.020$ \\
~ & ~ & Blue & 163.0 & $2.92 \pm 0.27$ & $1.16 \pm 0.04$ & $0.014 \pm 0.003$ \\
Per-emb 17 & 54.8 & Blue & 67.0 & $0.38 \pm 0.06$ & $1.56 \pm 0.06$ & $0.065 \pm 0.016$ \\
Per-emb 19 & 59.5 & Red & 144.0 & $0.06 \pm 0.02$ & $2.01 \pm 0.10$ & $0.105 \pm 0.038$ \\
Per-emb 20 & 62.1 & Red & 122.0 & $0.50 \pm 0.08$ & $1.40 \pm 0.07$ & $0.071 \pm 0.023$ \\
~ & ~ & Blue & 131.0 & $0.20 \pm 0.03$ & $1.70 \pm 0.05$ & $0.071 \pm 0.013$ \\
Per-emb 21 & 56.5 & Red & 273.0 & $(6.5 \pm 3.3)\times10^{-3}$ & $2.43 \pm 0.14$ & $0.178 \pm 0.077$ \\
~ & ~ & Blue & 52.0 & $0.16 \pm 0.03$ & $1.74 \pm 0.05$ & $0.079 \pm 0.017$ \\
Per-emb 22 & 43.9 & Red & 136.0 & $0.08 \pm 0.01$ & $1.96 \pm 0.04$ & $0.078 \pm 0.013$ \\
~ & ~ & Blue & 128.0 & $0.98 \pm 0.15$ & $1.19 \pm 0.05$ & $0.067 \pm 0.021$ \\
Per-emb 24 & 67.0 & Red & 90.0 & $1.56 \pm 0.13$ & $1.01 \pm 0.03$ & $0.075 \pm 0.015$ \\
Per-emb 25 & 63.4 & Red & 107.0 & $0.48 \pm 0.05$ & $1.38 \pm 0.04$ & $0.099 \pm 0.016$ \\
Per-emb 26 & 41.9 & Red & 163.0 & $0.13 \pm 0.02$ & $2.08 \pm 0.04$ & $0.042 \pm 0.006$ \\
~ & ~ & Blue & 163.0 & $0.19 \pm 0.03$ & $1.72 \pm 0.05$ & $0.071 \pm 0.014$ \\
Per-emb 27 & 50.2 & Red & 11.0 & $0.12 \pm 0.02$ & $1.98 \pm 0.07$ & $0.054 \pm 0.013$ \\
~ & ~ & Blue & 36.0 & $0.21 \pm 0.05$ & $1.71 \pm 0.08$ & $0.068 \pm 0.022$ \\
Per-emb 30 & 96.9 & Red & 116.0 & $0.44 \pm 0.13$ & $1.15 \pm 0.09$ & $0.196 \pm 0.076$ \\
Per-emb 34 & 97.6 & Red & 59.0 & $0.15 \pm 0.02$ & $1.48 \pm 0.05$ & $0.189 \pm 0.035$ \\
~ & ~ & Blue & 38.0 & $0.05 \pm 0.02$ & $1.89 \pm 0.17$ & $0.137 \pm 0.087$ \\
Per-emb 36 & 95.1 & Blue & 17.0 & $(9.4 \pm 12.5)\times10^{-13}$ & $8.23 \pm 0.36$ & $0.331 \pm 0.105$ \\
Per-emb 40 & 128.9 & Red & 109.0 & $0.62 \pm 0.07$ & $1.33 \pm 0.04$ & $0.070 \pm 0.014$ \\
Per-emb 46 & 228.6 & Blue & 121.0 & $(6.0 \pm 2.1)\times10^{-5}$ & $4.40 \pm 0.12$ & $0.077 \pm 0.016$ \\
Per-emb 50 & 101.4 & Red & 94.0 & $0.97 \pm 0.30$ & $1.25 \pm 0.13$ & $0.045 \pm 0.034$ \\
Per-emb 53 & 275.4 & Red & 62.0 & $0.16 \pm 0.01$ & $1.50 \pm 0.02$ & $0.140 \pm 0.010$ \\
~ & ~ & Blue & 71.0 & $0.020 \pm 0.001$ & $2.09 \pm 0.02$ & $0.140 \pm 0.013$ \\
Per-emb 56 & 310.4 & Red & 146.0 & $0.02 \pm 0.01$ & $2.57 \pm 0.22$ & $0.063 \pm 0.041$ \\
~ & ~ & Blue & 145.0 & $0.29 \pm 0.07$ & $1.71 \pm 0.10$ & $0.048 \pm 0.018$ \\
Per-emb 62 & 320.6 & Red & 16.0 & $(6.3 \pm 1.0)\times10^{-3}$ & $2.69 \pm 0.05$ & $0.102 \pm 0.015$ \\

\hline

\end{tabular}
\vspace{0.5em}

\begin{minipage}{0.95\linewidth}
\scriptsize
$^{\rm a}$ The red- or blue-shifted lobe of the protostellar outflow.\\
$^{\rm b}$ The best-fit position angle for the outflow lobe as determined by the fitting method.\\
$^{\rm c}$ The best-fit $a$ from the power-law fit in the form $y=ax^p$.\\
$^{\rm d}$  The best-fit $p$ from the power-law fit in the form $y=ax^p$.\\
$^{\rm e}$ The fraction of volume the outflow lobe occupies of its spherical dense molecular core, with uncertainties calculated by propagating through the uncertainties on $a$ and $p$.\\
\end{minipage}
\end{table*}

\begin{figure*}[t]
\centering

% --- Row 1 ---
\begin{minipage}{0.48\textwidth}
\centering
\includegraphics[width=\linewidth]{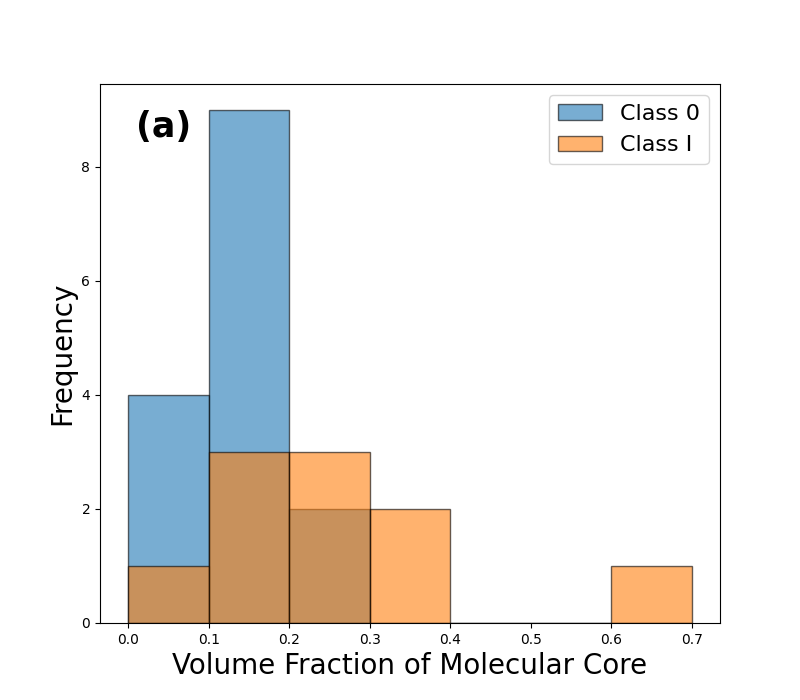}
\end{minipage}
\hfill
\begin{minipage}{0.48\textwidth}
\centering
\includegraphics[width=\linewidth]{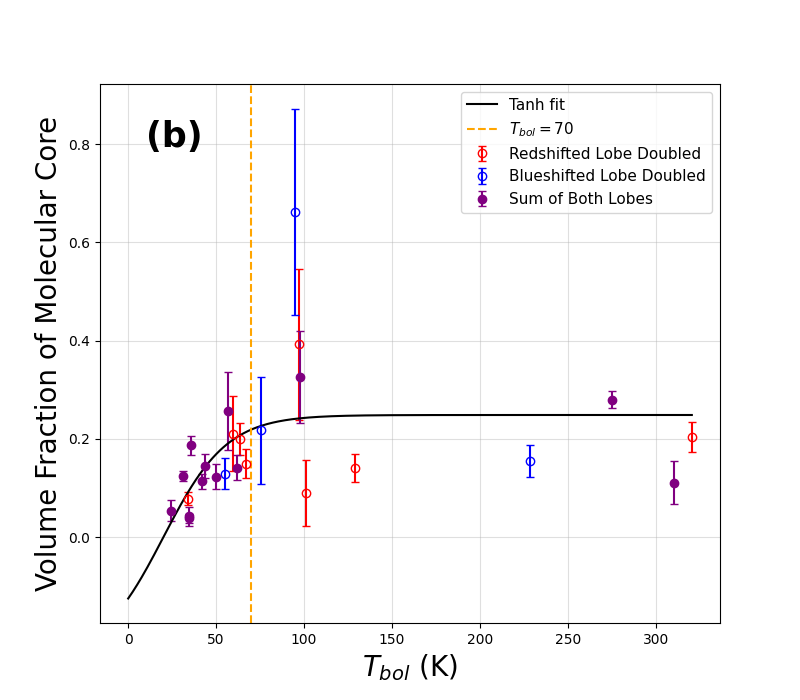}
\end{minipage}

\vspace{0.5em}

% --- Row 2 ---
\begin{minipage}{0.48\textwidth}
\centering
\includegraphics[width=\linewidth]{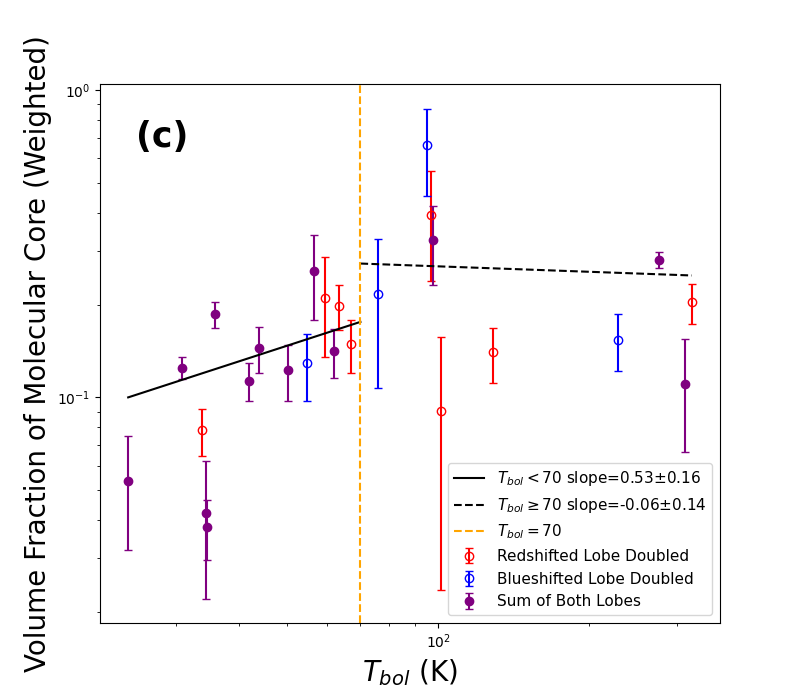}
\end{minipage}
\hfill
\begin{minipage}{0.48\textwidth}
\centering
\includegraphics[width=\linewidth]{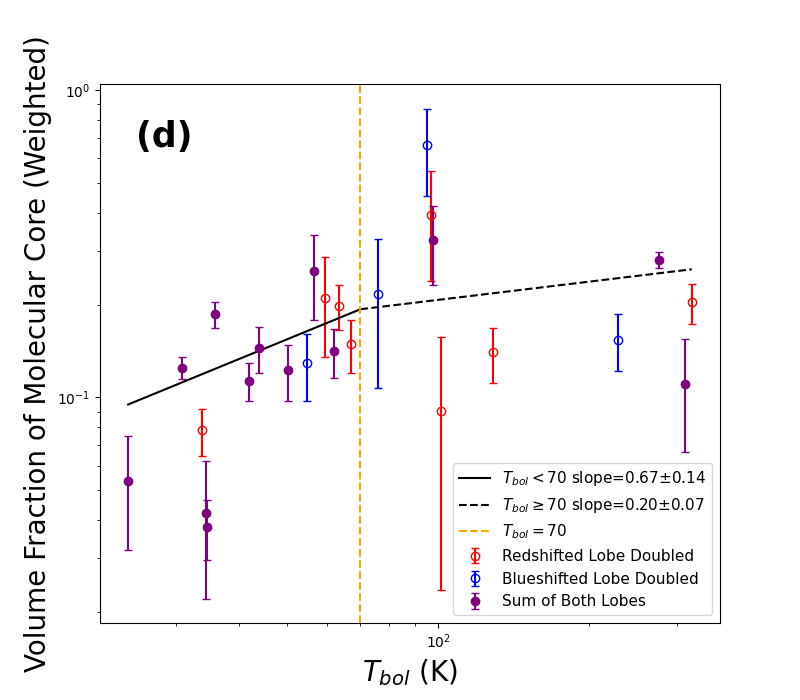}
\end{minipage}

\caption{(a) Histograms showing the distributions of our measured Class~0 (blue) and Class~I (orange) outflow fractional volumes. (b) Measured fractional volumes versus \tbol\ plotted on linear axes. The best-fitting hyperbolic tangent is overplotted with a solid black line. (c) Measured outflow fractional volume versus \tbol\ plotted on logarithmic axes. The best-fitting two-component power law, with the break point fixed at $T_{\mathrm{bol}} = 70$~K, plotted in solid and dashed black lines.  (d) Measured outflow fractional volume versus \tbol\ plotted on logarithmic axes. The best-fitting two-component power law in which the two components are forced to connect, with the break point fixed at $T_{\mathrm{bol}} \approx 70$~K. Open red circles denote red-only lobes (doubled), open blue circles blue-only lobes (doubled), and filled purple circles denote both lobes (summed).}

\label{fig:tempResults}

\end{figure*}

With the volume fraction of each outflow calculated from our power-law fit, we aim to investigate outflow evolution with protostellar age 
by repeating the analysis of \citet{Dunham2024}, who examined the trend between conical opening angle and \tbol, except replacing conical opening angle with outflow volume fraction. Panel (a) of Figure \ref{fig:tempResults} plots the volume fraction distributions of the Class~0 and Class~I outflows, where the total volume fractions are the sum of the redshifted and blueshifted lobes when both are fit, or twice the volume fraction of the single lobe when only one lobe is fit.  A two-sample Kolmogorov--Smirnov (KS) test returns a p-value of $p = 0.12$, which exceeds the commonly adopted significance threshold of 0.05 and thus fails to reject the null hypothesis that the two samples are drawn from the same underlying distribution. This result suggests that there is no statistically significant evidence for a difference between the Class 0 and Class I populations, although the relatively small value of $p$ may hint at a possible trend that could become significant with a larger sample size.
 
Panel (b) of Figure \ref{fig:tempResults} displays the volume fraction of the outflows as a function of \tbol\ in linear-linear space.
The median volume fraction increases from 0.129 for the Class~0 outflows to 0.217 for the Class~I outflows, and we calculate correlation coefficients between volume fraction and \tbol\ of 0.66 for Class~0 (moderate positive correlation) and $-$0.37 for Class~I (either no correlation or weak negative correlation).  Both the increase in median values and the correlation coefficients support the conclusion from \citet{Dunham2024} that outflows widen (increase in volume) throughout the Class~0 stage but do not continue to widen in the Class~I stage.

Additionally, overplotted in panel (b) of Figure \ref{fig:tempResults} is the best-fit hyperbolic tangent function of the form:
\begin{equation}
V_{\rm frac}(T) = b\,\tanh\!\big[k(T - T_0)\big] \qquad .
\end{equation} 
The hyperbolic tangent function was used by \citet{Dunham2024} because it captures both the approximately linear behavior of the Class~0 regime and the flattening behavior of the Class I regime (see Dunham et al.~for a detailed discussion of the utility of fitting this specific function). We perform an unweighted fit for direct comparison with \citet{Dunham2024}, who performed and reported an unweighted fit.
The best-fit parameters were estimated using a bounded nonlinear least-squares optimization (via \texttt{scipy.optimize.curve\_fit}), with physically motivated constraints enforcing positivity of all parameters. The values of the best-fit parameters are as follows: $b$~=~0.248, $T_0$~=~19.68, and 
$k$~=~0.027. The best-fit value of $b$~=~0.248 indicates
that outflow widening halts when the outflow reaches 25\% of the volume of its dense molecular core.  Additionally, the best-fit value of $k$~=~0.027 is in good agreement with the value of $k$~=~0.024 in the analysis of conical opening angles presented by \citet{Dunham2024}, who used this result to argue that the widening trend ceases very close to the Class 0/I boundary.  Finally, despite using a different method for identifying cavity edges, our results are broadly consistent with those of \citet{Habel2021}, who only reported three outflows with volume fractions greater than 25\% (and none with volume fractions greater than 40\%).

Panels (c) and (d) of Figure \ref{fig:tempResults} display the volume fraction of the outflows as a function of \tbol~ in log-log space, with weighted best-fit linear relationships (in log-log space) overplotted for the Class~0 and Class~I outflows (in panel (d), the break at \tbol~=~70~K is forced to be continuous).  The best-fit slopes are printed in the legends in each panel.  In both panels, the fits display a positive slope for the Class~0 outflows and a near zero slope for the Class~I outflows.  These fits are consistent with the findings presented in \citet{Dunham2024}, which suggests that protostellar outflows increase in volume until the protostar transitions to Class~I, at which point outflows appears to cease widening.

\section{Comparison Between Conical and Power-Law Morphologies}\label{sec:Comparison}

For each of the 25 outflows measured in this paper, we calculated the volume fraction of their spherical dense cores occupied by the conical outflows 
reported in \citet{Dunham2024}. This fraction is computed as:
\begin{equation}
f = 1 - \cos\left(\frac{\alpha}{2}\right)
\end{equation}
where $\alpha$ is the conical opening angle of the outflow reported by \citet{Dunham2024}. We emphasize here that the volume fraction for a conical outflow has no dependence on the radius of the core, as opposed to a power-law outflow as outlined in equations \ref{eq:volume_derivative} and \ref{eq:core_volume}. 

\begin{figure}[t]
\centering

\begin{minipage}{0.52\textwidth}
    \centering
    \includegraphics[width=\linewidth]{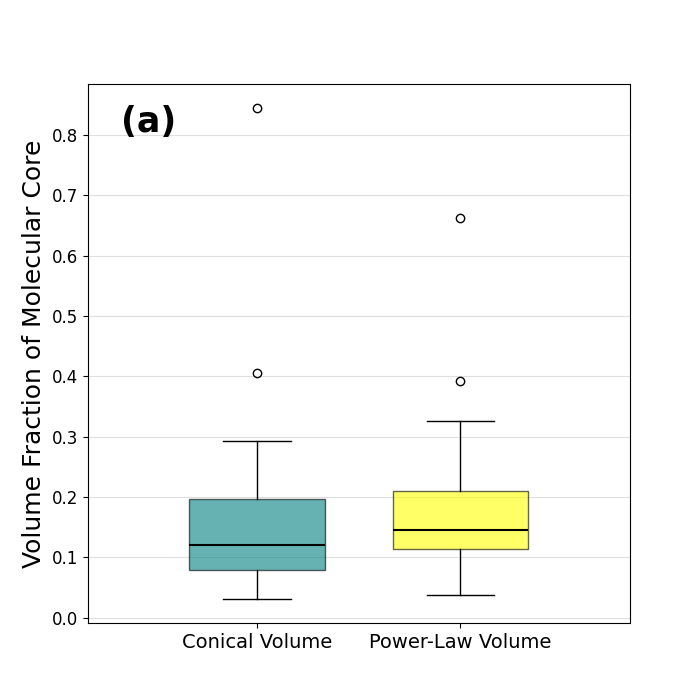}
\end{minipage}
\hfill
\begin{minipage}{0.52\textwidth}
    \centering
    \includegraphics[width=\linewidth]{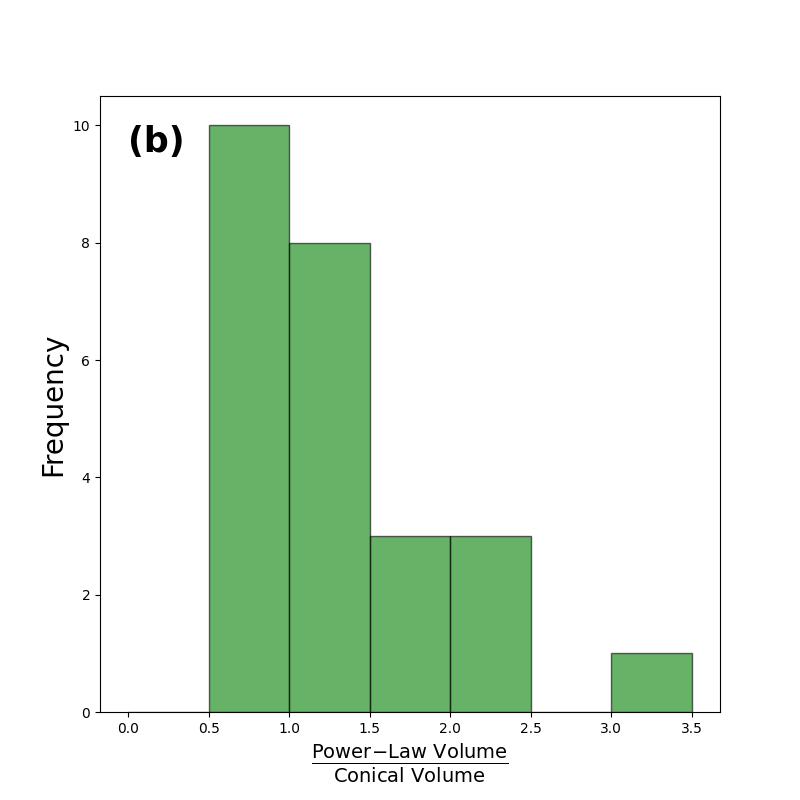}
\end{minipage}

\vspace{0.5em}

\caption{(a) Comparative box plot of our measured curved volumes and conical volumes obtained by the opening-angle method presented in \citet{Dunham2024}. (b) Histogram showing the distribution of our measured curved volumes divided by the respective conical volumes obtained by the opening-angle method presented in \citet{Dunham2024}.}
\label{fig:methodCompHists}

\end{figure}

The calculated power-law and conical volume fractions (and their ratios) for each outflow are presented in Table \ref{tab:vol_comp}. Panel (a) of Figure \ref{fig:methodCompHists} displays a comparative box plot of the power-law and conical-derived volume fractions.  In both methods, the majority of outflows occupy less than 20\% of their dense molecular core. Panel (b) of Figure \ref{fig:methodCompHists} displays the distribution of ratios between the power-law and conical volume fractions.  With mean and median values of 1.29 and 1.07, respectively, the power-law morphologies return, on average, only slightly larger volume fractions than conical morphologies.  While these results suggest that the conical morphologies assumed by \citet{Dunham2024} do not significantly bias their findings, the improved visual match between the outflows and the assumed power-law morphologies compared to conical morphologies represents an important step forward in accurately assessing the extents and impacts of protostellar outflows on their surroundings.

\begin{table*}[htbp]
\centering
\caption{Comparison of {\color{black} total volume fractions for outflows with assumed power-law and conical morphologies.}}
%power-law and conical volume cone-based volume fractions and curve-based measurements for each protostellar source.}
\label{tab:vol_comp}
\begin{tabular}{lccc}

\hline
Name &Power-Law Volume Fraction & {\color{black}Conical} Volume Fraction & $\frac{\mathrm{Power-Law\ Volume\ Fraction}}{\mathrm{Conical\ Volume\ Fraction}}$ \\
\hline
% Per-emb 1  & 0.053 & 0.036 & 1.47 \\
% Per-emb 2  & 0.125 & 0.060 & 2.08 \\
% Per-emb 3  & 0.078 & 0.090 & 0.87 \\
% Per-emb 5  & 0.197 & 0.094 & 2.10 \\
% Per-emb 6  & 0.217 & 0.134 & 1.62 \\
% Per-emb 10 & 0.038 & 0.063 & 0.60 \\
% Per-emb 11 & 0.042 & 0.032 & 1.32 \\
% Per-emb 17 & 0.129 & 0.176 & 0.73 \\
% Per-emb 19 & 0.211 & 0.196 & 1.07 \\
% Per-emb 20 & 0.142 & 0.121 & 1.17 \\
% Per-emb 21 & 0.234 & 0.080 & 2.94 \\
% Per-emb 22 & 0.145 & 0.118 & 1.23 \\
% Per-emb 24 & 0.149 & 0.143 & 1.05 \\
% Per-emb 25 & 0.199 & 0.097 & 2.04 \\
% Per-emb 26 & 0.113 & 0.060 & 1.88 \\
% Per-emb 27 & 0.123 & 0.156 & 0.78 \\
% Per-emb 30 & 0.392 & 0.405 & 0.97 \\
% Per-emb 34 & 0.326 & 0.257 & 1.27 \\
% Per-emb 36 & 0.663 & 0.844 & 0.79 \\
% Per-emb 40 & 0.140 & 0.070 & 2.01 \\
% Per-emb 46 & 0.154 & 0.228 & 0.68 \\
% Per-emb 50 & 0.091 & 0.113 & 0.80 \\
% Per-emb 53 & 0.280 & 0.293 & 0.96 \\
% Per-emb 56 & 0.111 & 0.147 & 0.75 \\
% Per-emb 62 & 0.204 & 0.196 & 1.04 \\

Per-emb 1 & $0.053 \pm 0.022$ & 0.036 & $1.47 \pm 0.59$ \\
Per-emb 2 & $0.125 \pm 0.010$ & 0.060 & $2.07 \pm 0.17$ \\
Per-emb 3 & $0.078 \pm 0.014$ & 0.090 & $0.87 \pm 0.15$ \\
Per-emb 5 & $0.187 \pm 0.019$ & 0.094 & $1.99 \pm 0.20$ \\
Per-emb 6 & $0.217 \pm 0.110$ & 0.134 & $1.62 \pm 0.82$ \\
Per-emb 10 & $0.038 \pm 0.008$ & 0.063 & $0.60 \pm 0.13$ \\
Per-emb 11 & $0.042 \pm 0.020$ & 0.032 & $1.32 \pm 0.63$ \\
Per-emb 17 & $0.129 \pm 0.032$ & 0.176 & $0.73 \pm 0.18$ \\
Per-emb 19 & $0.211 \pm 0.076$ & 0.196 & $1.07 \pm 0.39$ \\
Per-emb 20 & $0.142 \pm 0.026$ & 0.121 & $1.17 \pm 0.22$ \\
Per-emb 21 & $0.257 \pm 0.079$ & 0.079 & $3.24 \pm 1.00$ \\
Per-emb 22 & $0.145 \pm 0.025$ & 0.117 & $1.23 \pm 0.21$ \\
Per-emb 24 & $0.149 \pm 0.029$ & 0.143 & $1.05 \pm 0.21$ \\
Per-emb 25 & $0.199 \pm 0.033$ & 0.097 & $2.04 \pm 0.34$ \\
Per-emb 26 & $0.113 \pm 0.016$ & 0.060 & $1.88 \pm 0.26$ \\
Per-emb 27 & $0.123 \pm 0.025$ & 0.157 & $0.78 \pm 0.16$ \\
Per-emb 30 & $0.392 \pm 0.153$ & 0.405 & $0.97 \pm 0.38$ \\
Per-emb 34 & $0.326 \pm 0.094$ & 0.257 & $1.27 \pm 0.37$ \\
Per-emb 36 & $0.663 \pm 0.210$ & 0.844 & $0.79 \pm 0.25$ \\
Per-emb 40 & $0.140 \pm 0.029$ & 0.070 & $2.01 \pm 0.41$ \\
Per-emb 46 & $0.154 \pm 0.033$ & 0.228 & $0.68 \pm 0.14$ \\
Per-emb 50 & $0.091 \pm 0.067$ & 0.113 & $0.80 \pm 0.59$ \\
Per-emb 53 & $0.280 \pm 0.017$ & 0.293 & $0.96 \pm 0.06$ \\
Per-emb 56 & $0.111 \pm 0.044$ & 0.147 & $0.75 \pm 0.30$ \\
Per-emb 62 & $0.204 \pm 0.030$ & 0.196 & $1.04 \pm 0.15$ \\
\hline
\end{tabular}
\end{table*}

Assuming both conical and power-law outflow morphologies have their advantages and disadvantages. For conical morphologies, the method adopted by \citet{Dunham2024} is better able to characterize outflows without continuously detected edges.  Indeed, as outlined in Appendix~\ref{ap:untrace}, the power-law method requires well-defined outflow edges to be traced reliably and therefore cannot be applied to as many outflows. However, the power-law method excels at producing visually accurate tracings of protostellar outflows, including conical outflows, curved outflows (even those with extreme curvature), and outflows with asymmetrical lobes, as demonstrated by Figure~\ref{fig:theBigOne}.
For the outflows to which the power-law method can be applied, its ability to accurately capture the observed morphology may lead to more precise volume estimates, and consequently, any derived trends may be both more convincing and more physically meaningful.

\section{Discussion}\label{sec:Discussion}

\subsection{Implications for the Growth of Stars}

The results presented in Section \ref{fig:tempResults} suggest that, on average, outflows reach a maximum volume of around 25\% of the surrounding protostellar core.  Indeed, with a volume fraction of 66\%, Per-emb~36 is the only outflow in our sample with a volume fraction greater than 40\%. Under the assumption of spherical symmetry, and assuming that only mass within the geometric volume defined by the outflow can be removed by the outflow, a typical maximum volume fraction of 25\% implies that outflows can remove no more than 25\% of the initial core mass.  This is likely an upper limit to the true mass fraction removed, for three reasons:

\begin{enumerate}
\item Outflows generally reach this volume fraction only as the protostar evolves from the Class~0 to the Class~I stage. Consequently, some of the material that would eventually lie within the outflow cavity may accrete onto the protostar before the cavity attains its full extent. 
\item Our adopted core diameters may be lower limits to the true core diameters, as discussed in Section \ref{sec_obs_cores}.  As the assumed core diameter increases, an outflow with a fixed power-law morphology will occupy a decreasing fraction of the total volume of the core for all values of $p>1$.
\item Rotational flattening redistributes the core mass, decreasing the fraction of material near the rotation axis, where the outflow resides, and increasing the mass concentration toward the mid-plane. 
\end{enumerate}

To further quantify the third point listed above, we took the core density distributions from the full set of 2-D evolutionary radiative transfer models presented by \citet{dv12} and carved out outflow cavities with the best-fit power-law parameters for each outflow fit in this study.  These density distributions adopt the \citet{tsc84} solution for the collapse of a slowly rotating cloud core for 23 cores over a range of initial masses and rotation rates, and are calculated at each of several hundred timesteps over the full collapse of each core \citep[see][for details]{dv12}.  The \citet{tsc84} solutions naturally include the effects of rotational flattening, thus for each best-fit power-law listed in Table \ref{tab:vol_comp}, for each model density profile where the model outer radius is within a factor of two of the observed core radius as listed in Table \ref{tab:diameters}, we set the density equal to zero within the outflow cavity defined by that power-law and re-calculate the total core mass.  We find that the mass fractions removed by clearing these cavities are, on average, 24\% lower than the volume fractions occupied by the cavities.  Thus, the true upper limit for the fraction of the initial core mass that outflows can remove may be closer to 20\% than 25\% (reducing 0.25 by 24\% lowers the fraction to 0.19).

Given all of these points, our results do not support the hypothesis that protostellar outflows are solely responsible for removing the 50\%~--~80\% of the initial core mass necessary for there to be a one-to-one mapping between initial dense core mass and final stellar mass (see Section \ref{sec:intro}), in agreement with the conclusions of both \citet{Habel2021} and \citet{Dunham2024}.  Our work also addresses the suggestion of \citet{Myers2023} that assuming conical morphologies may underestimate the true volumes of curved outflows.  While we do indeed find that our method yields larger volume fractions on average (see  Section~\ref{sec:Comparison}), the differences are not large, and even with properly accounting for their curved morphologies, outflows are not observed to be wide enough to clear 50\% or more of the initial core mass.  If outflows are indeed responsible for removing half or more of the initial dense molecular core mass, they must sweep up and entrain a significant fraction of mass that originates from outside of their volume.

\subsection{Future Work}\label{sec_discussion_future}

With the successful development of this new method for analyzing the morphologies of protostellar outflows, future work must concentrate on the following areas of investigation:

\begin{enumerate}
    \item As was the case with the results of \citet{Dunham2024}, the current trends on outflow widening seen in the relatively small MASSES sample are suggestive but not yet definitive.  This analysis method must be applied to a much larger sample of protostellar outflows, with a particular focus on increasing the number of Class~I outflows analyzed in this manner. Relatedly, given that Class~I outflows are often less well-detected due to the lower density of surrounding gas, we intend to develop future improvements to our analysis pipeline to more robustly handle outflows with less well-defined and/or less continuous edges.  Finally (and also on this topic), future work must carefully examine large samples of Class~I protostars to evaluate if very wide outflows are being missed due to not exhibiting the canonical bipolar morphology seen in more collimated outflows.
    \item At present, no attempts are made to correct for the effects of inclination (in essence, the results presented in this paper assume all outflows are viewed with edge-on inclinations).  We intend to pursue a follow-up study where we generate model outflow cavity images over a large range of values for $a$ and $p$, project these cavities over a grid of inclination angles, and then apply our fitting method to the projected model images.  We can then compare the fit results for the observed outflows to these model fit results.  In cases where the inclination is known, we can use such a comparison to determine the intrinsic rather than projected outflow geometry, and in cases where the inclination is not known, we can use such a comparison to assess the range of possible intrinsic outflow geometries.
    \item While $^{12}$CO is the most commonly used outflow tracer, at the low velocities where outflows are typically the widest, $^{12}$CO can be both optically thick and sufficiently extended (due to ambient emission from the molecular cloud) to be partly or fully resolved out in interferometer observations.  Consequently, it is possible for $^{12}$CO observations to underestimate the true widths of outflows.  Indeed, several specific examples have been found where outflow morphologies are narrower in $^{12}$CO images compared to near- and mid-infrared scattered light \citep[e.g.,][]{arce2013,Velusamy2014,zhang2016}.  Additionally, \citet{Velusamy2014} showed a few specific cases where $^{13}$CO images traced the full extents of infrared scattered light cavities even when $^{12}$CO did not.  Future work must be devoted to applying our analysis pipeline to $^{13}$CO observations of outflows to investigate if the volume fractions are systematically underestimated in the $^{12}$CO images.
    
\end{enumerate}

\section{Conclusions}\label{sec:Conclusion}

In this paper, we use \cojtwo~observations from the MASSES project to measure the geometries of protostellar outflows in the Perseus Molecular Cloud. We summarize our results as follows:

\begin{enumerate}
  \item We successfully developed a Python pipeline to trace the edges of protostellar outflows with curved geometries and then fit power-laws to these edges that show excellent agreement with curves that would be drawn by hand.
  \item We successfully applied this pipeline to 25 of the 46 protostellar outflows analyzed by \citet{Dunham2024}. Of these 25 outflows, 15 are driven by Class 0 protostars, and 10 are driven by Class I protostars.
  \item By directly comparing the outflow volumes derived from our power-law fits to those obtained assuming conical outflow morphologies, we find that the power-law fits give slightly larger volumes on average (by mean and median factors of 1.29 and 1.07 respectively).  Our results suggest that assuming conical morphologies is suitable for large survey studies, but power-law morphologies give better visual matches to the outflows and can yield substantially different volumes on a case-by-case basis.  
  \item When plotting fractional outflow volume (compared to the volume of the spherical core out of which the protostar is forming) versus \tbol, we find that protostellar outflows grow in volume during the Class~0 phase (up until \tbol~=~70~K), then cease to grow in the Class~I phase. These findings agree with the trend in opening-angle evolution presented by \citet{Dunham2024}.
  \item Our calculated outflow volumes suggest that outflow growth may halt once the outflow volume reaches approximately $25\%$ of the dense molecular core volume. Such outflows may not be capable of clearing more than 20\%~--~25\% of the initial core mass. These results indicate that outflows alone may not explain the $\sim$2/3 of the initial dense core mass that must be removed in order to match observed star formation efficiencies on dense core scales, unless a significant fraction of the mass ejected in outflows originates from outside of the outflow volume.
\end{enumerate}

This paper represents an important step forward in assessing the role played by outflows in regulating star formation and setting the star formation efficiency on dense core scales.  Nevertheless, future work is needed along multiple avenues of investigation, as was discussed in Section \ref{sec:Discussion}.

\section*{Acknowledgements}

MR and MMD acknowledge financial support from the Keck Northeast Astronomy Consortium (KNAC).  The authors acknowledge Namson Nguyen for preliminary work on fitting outflows, and the anonymous referee for comments that have improved the quality of this paper.  This research has made use of NASA's Astrophysics Data System (ADS).  It has also made use of the Science Explorer, funded by NASA under Cooperative Agreement 80NSSC21M00561.

This work is based on data obtained by the MASSES SMA large-scale project, which would not have succeeded without the assistance and support provided by Charlie Qi, Glen Petitpas, Qizhou Zhang, Garrett ‘Karto’ Keating, Eric Keto, and Ray Blundell. The Submillimeter Array is a joint project between the Smithsonian Astrophysical Observatory and the Academia Sinica Institute of Astronomy and Astrophysics and is funded by the Smithsonian Institution and the Academia Sinica. The authors wish to recognize and acknowledge the very significant cultural role and reverence that the summit of Maunakea has always had within the Native Hawaiian (Kānaka Maoli) community. We are most grateful to have the opportunity to use observations obtained from this mountain.  

\software{Astropy \citep{Astropy2013, Astropy2018}, Numpy \citep{Harris2020}, SciPy \citep{Virtanen2020}, Matplotlib \citep{Hunter2007}, scikit-learn \citep{Pedregosa2011}}

\appendix

\section{Untraceable Lobes}\label{ap:untrace}

In this study, we were only able to fit 25 of the 46 protostellar outflows studied in \citet{Dunham2024}. Additionally, for 12 targets, only one of the two outflow lobes were traceable. When analyzing total outflow volumes, the 
red and blue lobes were combined when both were traceable, and doubled when only one lobe was traceable. Below, we describe the primary reasons why outflows were not considered traceable by our method:

\begin{enumerate}

\item \textbf{Poorly Defined Edges.} 
Since our method traces the edges of the outflows by identifying the first and last pixels in the outflow along each transverse row of pixels across the outflow, cases that do not have clearly defined, continuous edges cannot be accurately traced by our method \citep[see, for example, Per-emb~15 in Figure~3 of][]{Dunham2014a}.

\item \textbf{Overlapping Outflows.} 
Our method does not work when outflows from two or more protostars overlap \citep[see, for example, L1448N-NW and L1448N-B in Figure~5 of][]{Dunham2024}.

\item \textbf{Very Small Outflows.} 
For outflows that occupy an especially small number of pixels in the map, too few edge pixels are traced by our method to provide a convincing power-law fit \citep[see, for example, Per-emb~13 in Figure~3 of][]{Dunham2024}.

\item \textbf{Asymmetry.} 
Since our method collapses the two edges of an outflow lobe into the same quartile to be traced, it essentially assumes a symmetric power-law shape. As such, outflows that display asymmetrical lobes (including asymmetries due to outflow precession) cannot be fit with our method \citep[see, for example, Per-emb~9 in Figure~3 of][]{Dunham2024}.  

\end{enumerate}

\bibliographystyle{aasjournalv7.1.bst}
\bibliography{bibliography}

\end{document}